%% file: main.tex
\documentclass[acmsmall,screen,nonacm]{acmart}
\makeatletter
\@ifpackageloaded{newtxmath}{}{\usepackage{lmodern,amssymb}}
\makeatother
\usepackage{amsmath,tabularx,xspace,tikz}
\usetikzlibrary{arrows.meta,positioning}
\definecolor{ink}{HTML}{153554}
\definecolor{teal}{HTML}{10685E}
\definecolor{rust}{HTML}{9A4021}
\newcommand{\sys}{MLIRQ\xspace}
\newcommand{\qrisk}{QRisk\xspace}
\newcommand{\rz}{R_z}
\newcommand{\cz}{\mathrm{CZ}}
\newcommand{\sx}{\mathrm{SX}}
\newcommand{\catalog}{\mathcal P}
\newcommand{\code}[1]{\texttt{#1}}
\acmJournal{PACMPL}
\acmNumber{OOPSLA}
\setcopyright{none}
\acmDOI{}
\acmISBN{}
\begin{document}
\title[MLIRQ: An Extensible Compiler Infrastructure for Quantum Computing]{MLIRQ: An Extensible Compiler Infrastructure\texorpdfstring{\\}{ }for Quantum Computing}
\author{Jiyuan Wang}
\affiliation{%
  \department{Department of Computer Science}
  \institution{Tulane University}
  \city{New Orleans}
  \state{Louisiana}
  \country{USA}%
  \quad\href{mailto:wjiyuan@tulane.edu}{\texttt{wjiyuan@tulane.edu}}}
\email{wjiyuan@tulane.edu}
\authorsaddresses{Author's Contact Information: Jiyuan Wang, Department of Computer Science,
  Tulane University, New Orleans, Louisiana, USA,
  \href{mailto:wjiyuan@tulane.edu}{wjiyuan@tulane.edu}}
\renewcommand{\shortauthors}{Jiyuan Wang}
\input{abstract}
\maketitle
\hypersetup{citecolor=teal,linkcolor=teal,urlcolor=ink}
\hypersetup{pdfauthor={Jiyuan Wang}}

\input{intro}
\input{design}

\input{specialization}
\input{evaluation}

\input{discussion}
\bibliographystyle{ACM-Reference-Format}
\bibliography{references}
\end{document}

%% file: abstract.tex
\begin{abstract}
A quantum compiler may need to preserve a layout chosen upstream,
assign logical qubits to ions, or track moving atoms. Each choice
changes what a later pass can assume about the program. We present
MLIRQ, a compiler infrastructure in which extensions register program
representations, hardware capabilities and passes separately. A planner
checks their composition before execution. At run time the host checks
each proposed output and can also check what changed relative to its
input. This distinction lets a native MLIR pass reorder an already
mapped Qiskit circuit without remapping it, then pass the result to a
scheduler that enforces device-specific exclusions.

We added superconducting, trapped-ion and neutral-atom models without
editing the planner. All 72 primary outputs on 24 small circuits passed
model, operator and readout checks. Snapshots isolated 72 of 72 injected
writes by analyses, but did not detect incorrect counts. Median paired
execution times were $2.59$--$4.61$ times those of a custom Qiskit
adapter running the same algorithms. On five fixed inputs, switching
the target reversed which 31 pattern occurrences the compiler removed.
A second pass eliminated the specified timing conflicts while retaining
those rewrites. On IBM Fez and Marrakesh, however, eliminating the
selected patterns did not consistently reduce output error. The
experiments distinguish the compiler's ability to enforce a device
policy from the evidence needed to deploy it.
\end{abstract}

%% file: intro.tex
\section{Introduction}

Consider a pass that delays one of two controlled-Z (CZ) gates when
their physical edges interfere. A developer can write the scheduling
rule in a few lines. Deciding where it belongs in a compiler is harder.
Before mapping, a qubit index need not identify a physical site. After
mapping, two individually legal gates may still be undesirable to run
together. After scheduling, a pass that reorders even commuting gates
can invalidate the start times. All three programs can look like lists
of gates on numbered wires.

The problem recurs when adding a hardware architecture. On a fixed
superconducting layout, the scheduler needs physical operands and
instruction durations. In an ion model, synthesis changes which native
operations will execute. In a zoned neutral-atom array, a placement
that makes a CZ possible now can obstruct a later move. Scheduling
the last case requires knowing where the atoms are along a trajectory.
Adding another edge predicate to a coupling graph would leave that
information implicit.

Developers can already configure passes and targets in several
compilers~\cite{plugins,pm,tket,bqskit,mlirpm}. For example,
Qiskit can select a layout, route interactions and
translate gates to an instruction set~\cite{stages,target}. A client
with a logical program should be able to reuse those decisions. A
client supplying the output of that same compiler should be able to
\emph{retain} them: mapping again can change the very qubits that
motivated a downstream intervention. We ask what a compiler extension
must declare so that both clients can use it and the host can reject
a misplaced pass.

\paragraph{Approach.}
\sys makes the decisions already recorded in a program explicit at
pass boundaries. The developer registers a named representation and
its verifier, an architecture provider describing a particular device,
and the passes that consume or produce that representation. A finite
recipe connects these components. A logical recipe can choose among
three architecture-specific paths. A physical recipe can start at
the result of Qiskit mapping, change the gate order, bind the result
to a target and schedule it. The planner knows how to connect the
steps; the plugins know what makes a particular move, angle or
schedule legal.

Two checks serve different purposes. A verifier can decide that a
new program is legal on a device. It cannot tell from that program
alone whether a pass changed the input's layout or exchanged two
noncommuting gates. A representation can therefore also specify a
relation between a proposed replacement and its predecessor. We
use this relation when a separately invoked MLIR optimizer returns
a permutation of physical instructions. When a pass instead changes
representations, for example from an atom placement to a trajectory,
the extension author must justify the conversion.

\paragraph{Contributions.}
\begin{itemize}
\item We give a composition rule for independently registered
representations, device capabilities and passes. We establish when
declared analyses are fresh and distinguish that property from the
correctness of an analysis (Section~\ref{sec:design}).
\item We implement two complementary post-mapping extensions.
One permutes commuting gates under a device-specific objective derived
from \qrisk~\cite{qrisk,qriskcode}; the other constrains the overlap
of operations on disjoint edges. We give the preservation argument
for the first and the timing conditions checked for the second
(Section~\ref{sec:pass}).
\item We study the changes needed to extend three hardware models,
the faults that escape the host, and the cost of isolation. We then
hold the input fixed while switching the device, and separately
measure output error on hardware (Section~\ref{sec:eval}).
\end{itemize}

The distinction between these last two tests matters. On the same
five mixed inputs, selecting Fez removes all 31 Fez occurrences and
leaves all 31 Marrakesh occurrences. Selecting Marrakesh reverses
that choice. On a separate hardware corpus, neither processor shows
a consistent improvement across dates. A compiler can implement a
preference precisely even when the preference is a poor predictor
of physical performance.

%% file: design.tex
\section{Composing representations, hardware models and passes}
\label{sec:design}

\input{figures/architecture}

A developer makes two choices before a recipe runs: which program
representations to expose, and which transformations may connect them.
Figure~\ref{fig:arch} shows the resulting choices for three hardware
models. The levels describe commitments already made about the
program. They are not four mandatory passes or four C++ dialects.
For example, an ion assignment and an atom placement both sit at L1.
Only the latter must say which storage sites the atoms occupy. A pass
that requires those sites must name the atom representation, not
simply request an L1 value.

In the prototype, a Python host owns this registry and runs the
plan. Most extensions use Python values, including representations
whose carrier is a Qiskit circuit. The physical reordering extension
crosses a process boundary into a C++ MLIR dialect
(Section~\ref{sec:pass}). Other extensions do not have to translate
their representations into that dialect.

\subsection{What a plugin declares}

\paragraph{Representation.}
An IR registration names a payload type $r$ and gives it a level
$\ell(r)\in\{0,1,2,3\}$, required capabilities $K_r$, a verifier
$V_r(x,d)$ and an optional preservation check $B_r(x,x')$.
The verifier inspects a single value for a device $d$.
The preservation check compares the before and after values when a
transformation returns the \emph{same named representation}.
Two IRs at the same level need not have the same payload or verifier.
A compiler author who changes representations must supply the relevant
semantic argument for that conversion.

\paragraph{Hardware provider.}
A provider registers a named, revisioned device, its capability set
$K_d$, and a method producing a JSON description. The registry copies the
device at registration and again for planning and execution. The Qiskit
provider retains a \code{Target}, a set of reserved physical indices and a
fingerprint of supported operations, parameters, ordered operands and
properties. A capability such as \code{qiskit.target} selects an interface;
it does not certify that a particular two-qubit operation is possible.
That depends on its operands and is checked against the snapshot.
A reservation violation rejects a result; the provider does not implement
a reservation-aware router. The host must pair the right name with the
right device. A digest detects a changed snapshot, not a false identity.

\paragraph{Pass.}
Each pass declares its source IR, an optional output IR, required
capabilities, named analyses and an options checker. An analysis returns
JSON metrics. A transformation returns a proposed value and metrics.
The host registers callbacks explicitly in a local registry. A versioned
JSON recipe selects an architecture, input, output and ordered list of
passes with options. It cannot import Python code. This restriction makes
the choice of extensions explicit; registered callbacks remain trusted code.

\paragraph{A concrete registration.}
For example, the timing extension adds an IR, a transformation
and an analysis. The following declarations use the registry API;
\code{BOUND} denotes \code{qiskit.bound}. The architecture provider
supplies clock and alignment information under \code{sc.timing}.
\begin{quote}
\small
\begin{verbatim}
TIMED = "sc.timed"
registry.register_ir(IRSpec(TIMED, 3, verify_schedule,
                            capabilities=("sc.timing",)))
registry.register_pass(PassSpec("sc.schedule", BOUND, TIMED,
                                 _schedule, check_options=_options))
registry.register_pass(PassSpec("sc.exposure", TIMED, None,
                                 exposure))
\end{verbatim}
\end{quote}
Here \code{exposure} names the callback that replays a schedule
and reports its conflicts. Its \code{None} output declares an
analysis: it cannot supply a replacement program. The scheduler
can supply one. Even if it reports zero overlaps, the host calls
\code{verify\_schedule} on the proposed result.

\subsection{Planning and running a recipe}
\label{sec:plan}

Let $(r,A)$ be the current representation and the set of available
analysis names. A nonempty recipe starts at $(r_{\rm in},\varnothing)$. For a
step $s$, write $r'$ for its output representation, or $r$ for an
analysis. After resolving names and checking options, the planner
requires
\begin{align}
 \mathrm{source}(s)&=r, &\ell(r')-\ell(r)&\in\{0,1\},\nonumber\\
 K_r\cup K_s\cup K_{r'}&\subseteq K_d, &
 \mathrm{requires}(s)&\subseteq A. \label{eq:plan}
\end{align}
For an analysis, the successor is $(r,A\cup\{\mathrm{name}(s)\})$.
For a transformation it is $(r',\varnothing)$, even when $r'=r$.
The final type must equal the requested output. A missing requirement
rejects the whole recipe before any pass runs. For instance,
\code{physical.resources} can feed a capacity check. If a physical
rewrite intervenes, the same check requires a fresh resource analysis.
The planner does not try to infer that a particular rewrite happens to
preserve the footprint.

\begin{proposition}[Fresh declared inputs]
Assume that copies of registered values do not share mutable state
with their originals and that callbacks communicate only through the
host. For a planned recipe, every analysis supplied to a step in a successful
execution was computed on the current representation after the most
recent transformation, or on the input if none has occurred.
\end{proposition}
\begin{proof}
Initially the plan and execution both have empty analysis sets.
An analysis runs on a copy of the current value, leaves the value
unchanged and records its result under its name. A transformation clears
the entire set after validating its candidate. These are exactly the
planner's two updates. By induction, every name required in
Eq.~\eqref{eq:plan} is available on the current value. The executor passes
only those named results, as copies. A failed step has no successor.
\end{proof}

The proposition concerns the registry's data flow, not arbitrary Python
programs. A callback could read
a stale global cache or return an incorrect metric. The system neither
checks the mathematical meaning of an analysis nor rolls back external
side effects. On each transformation, it checks $V_{r'}(x',d)$ before
replacing the current value, then $B_r(x,x')$ if applicable. An execution
failure identifies the input or failing step and yields no partial
result. An ordered trace retains earlier metrics for inspection without
making them available as current analyses.

\subsection{Logical and physical entry points}

\paragraph{Logical entry.}
The shared \code{portable.logical} verifier has no device requirement.
It currently uses a Qiskit \code{QuantumCircuit} as its carrier, restricted
to H, X, $R_z$, CX, CZ and terminal measurements. It rejects unbound
parameters, nonfinite angles, preassigned layouts, timing, reset,
classical control and repeated measurement destinations.
The manifest records source indices, operands, labels, parameters,
global phase and a digest. The superconducting bridge checks capacity
and returns the same circuit as \code{qiskit.logical}, which requires a
Qiskit target. The next pass delegates layout, routing and translation
to Qiskit. Input indices identify the logical source; they are not a
claim that every synthesized gate has a unique logical ancestor.

\paragraph{Physical entry.}
The physical verifier interprets flat circuit indices as physical
positions. An attached layout records earlier decisions and is never
applied again. The adapter accepts the standard H, X, Z, SX, $R_z$, CX
and CZ classes on target-supported operands, as well as barriers and
computational-basis measurements. Each measured wire retires; unmeasured
wires may remain live. Classical writes retain their original order.
Parameters must be bound and finite. Delay, scheduled circuits, reset,
reuse, dynamic control and out-of-vocabulary gates are rejected.
The two entry contracts therefore differ even where their payloads
share a Python class.

\paragraph{Binding and output.}
Binding pairs each operation with its ordered operands, exact parameter
bits, label and available duration and error fields. Verification
recomputes this table against the current snapshot. An optional analysis
estimates earliest finish times by advancing the clocks of participating
wires. A missing gate duration yields an unknown estimate, not zero.
A package contains the device description, QPY bytes and a digest.
The writer reloads the circuit and checks its instruction stream and
context. A host can also register an edge-indexed L2 view whose
verifier recomputes the list of CX positions from the bound program.
The timing extension takes a third route from the bound circuit to
an L3 schedule. None of these paths produces pulses or submits a
hardware job.

\subsection{Changing the physical representation}

Consider a CX on logical wires 0 and 1. On the Qiskit path, the
mapper chooses physical wires and may insert routing operations.
The next two plugins instead preserve the two logical identities
throughout compilation. Each registers three IRs and three transformations.
Both consume the same logical manifest and return versioned JSON,
but the contents of those packages differ.

\paragraph{Trapped ions.}
The \code{ion.assign} pass maps each wire to a distinct available
ion. Any pair can interact, but gates execute serially. The
\code{ion.lower} pass uses the Forte basis of GPi, GPi2 and
ZZ~\cite{ionnative}. For CX it places a Hadamard on the target before
and after CZ. The decomposition uses
\[
  \mathrm{CZ}=e^{-i\pi/4}
   \bigl(R_z(-\pi/2)\otimes R_z(-\pi/2)\bigr)\,
   \mathrm{ZZ}(1/4),\qquad
   \mathrm{ZZ}(t)=\exp(-i\pi t Z\otimes Z).
\]
The distinction between axis phase and rotation angle matters:
$R_z(a)=\mathrm{GPi}(a/(4\pi))\,\mathrm{GPi}(0)$ for $a$ in radians
and GPi phases in turns. The circuit phase includes the scalar
correction for every CZ. After \code{ion.emit}, a decoder evaluates
the native matrices directly, without calling the lowering pass.

\paragraph{Neutral atoms.}
We model a zoned array with mobile atoms~\cite{zacmodel}.
The \code{atom.place} pass assigns each wire an atom and a home
site in storage. For each CZ, \code{atom.schedule} searches ordered pairs of
interaction sites and both move orders. Each move follows a straight
segment. The scheduler executes CZ, then reverses the moves. A failed
search means that this serial strategy found no route.

After \code{atom.emit}, the decoder replays events from the initial occupancy.
It checks the distance from each stationary atom to the entire
segment, since a move with two safe endpoints can still collide
midway. At CZ, the two atoms must occupy interaction sites within
range, with no spectator in range of either. Readout uses the home
sites. The scheduler and replay share geometric predicates but
maintain separate occupancy states. The logical oracle follows atom
identities, not the sites those atoms visit.

%% file: figures/architecture.tex
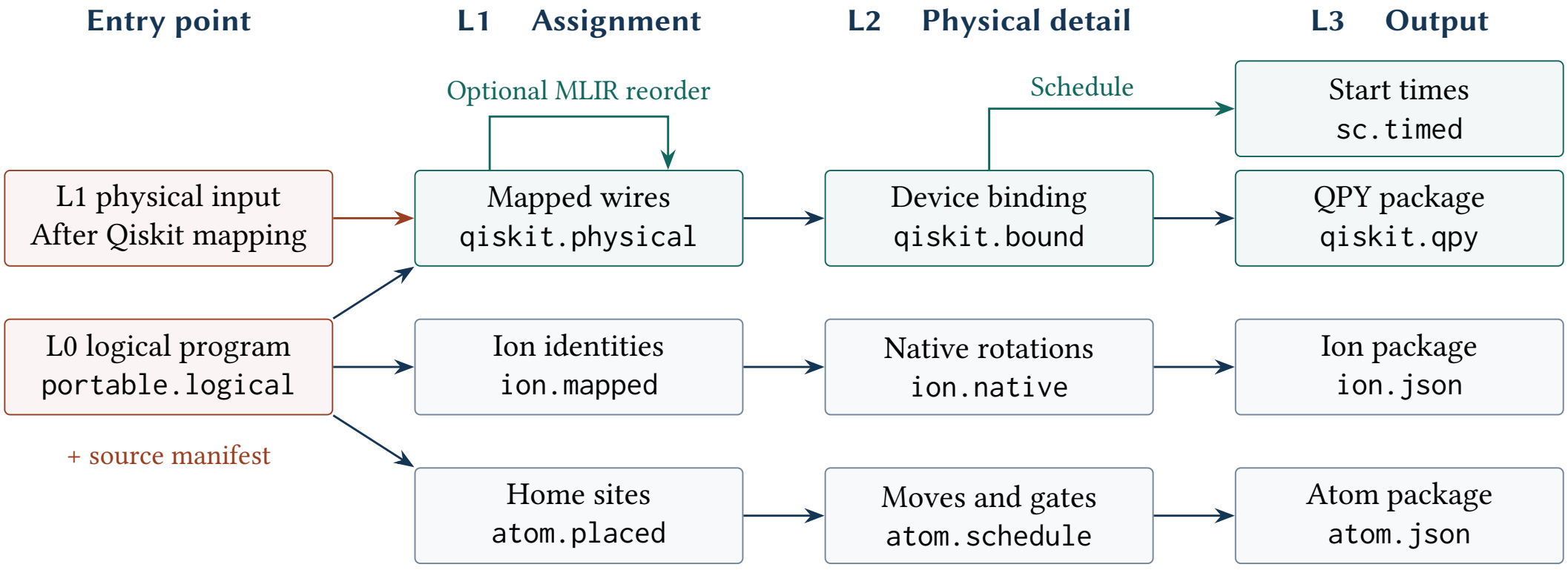
\begin{figure}[t]
\centering
\resizebox{\linewidth}{!}{%
\begin{tikzpicture}[x=1cm,y=1cm,>=Stealth,font=\small,
  state/.style={draw=ink!60,fill=ink!3,rounded corners=1.5pt,
    minimum height=9.5mm,minimum width=3.26cm,inner sep=2pt,align=center},
  sc/.style={state,draw=teal,fill=teal!5},
  entry/.style={state,draw=rust,fill=rust!5},
  flow/.style={->,ink,semithick},
  head/.style={font=\sffamily\bfseries\small,text=ink},
  tag/.style={font=\footnotesize,align=center}]
\node[head] at (0,1.94) {Entry point};
\node[head] at (4.08,1.94) {L1 \quad Assignment};
\node[head] at (8.16,1.94) {L2 \quad Physical detail};
\node[head] at (12.24,1.94) {L3 \quad Output};
\node[entry] (in) at (0,-1.48) {L0 logical program\\\texttt{portable.logical}};
\node[tag,text=rust] at (0,-2.35) {+ source manifest};
\node[sc] (a) at (4.08,0) {Mapped wires\\\texttt{qiskit.physical}};
\node[sc] (b) at (8.16,0) {Device binding\\\texttt{qiskit.bound}};
\node[sc] (e) at (12.24,0) {QPY package\\\texttt{qiskit.qpy}};
\node[sc] (f) at (12.24,1.09) {Start times\\\texttt{sc.timed}};
\node[entry] (src) at (0,0) {L1 physical input\\After Qiskit mapping};
\draw[flow,rust] (src)--(a);
\draw[flow] (a)--(b);
\draw[flow] (b)--(e);
\draw[flow,teal] (b.north) |- node[pos=.69,above,tag] {Schedule} (f.west);
\coordinate (ll) at ([xshift=.75cm]a.north west);
\draw[flow,teal] (ll) -- ++(0,.53) -| ([xshift=-.75cm]a.north east);
\node[tag,teal] at (4.08,1.25) {Optional MLIR reorder};
\node[state] (i) at (4.08,-1.48) {Ion identities\\\texttt{ion.mapped}};
\node[state] (n) at (8.16,-1.48) {Native rotations\\\texttt{ion.native}};
\node[state] (ip) at (12.24,-1.48) {Ion package\\\texttt{ion.json}};
\node[state] (u) at (4.08,-2.96) {Home sites\\\texttt{atom.placed}};
\node[state] (v) at (8.16,-2.96) {Moves and gates\\\texttt{atom.schedule}};
\node[state] (ap) at (12.24,-2.96) {Atom package\\\texttt{atom.json}};
\draw[flow] (in.east) -- (i.west);
\draw[flow] (in.north east) -- (a.south west);
\draw[flow] (in.south east) -- (u.north west);
\draw[flow] (i)--(n);\draw[flow] (n)--(ip);
\draw[flow] (u)--(v);\draw[flow] (v)--(ap);
\end{tikzpicture}}
\caption{Three paths through the registry. Boxes name representations;
arrows denote transformations, with the bridge and mapping steps
combined on the diagonal into \texttt{qiskit.physical}. The physical
entry joins that path without remapping. The upper branch can emit a
schedule instead of a QPY package. Ion and atom packages describe
offline models.}
\label{fig:arch}
\Description{A logical input branches to a mapped circuit, assigned ions
or placed atoms. Only the superconducting path also accepts an already
mapped circuit. The branches share a planner but carry different data.}
\end{figure}

%% file: specialization.tex
\section{Composing device-specific reordering and scheduling}
\label{sec:pass}

Two extensions act on the same mapped circuit. The first, P, chooses
a permutation of physical instructions. The second, C, assigns start
times. Neither should decide where a logical qubit lives.
We first describe P. The host registers
\code{qrisk.mitigate} as an L1-to-L1 transformation and supplies its
catalog and native executable. Neither is an input to the general
planner. Profiles come from \qrisk, which also provides its own
transformation~\cite{qrisk,qriskcode,baseline}. We use the historical
sequences as preferences, not as assertions about current device noise.

\subsection{A fixed input, two decisions}

Write a gate as an operator followed by its physical arguments in
execution order. Two catalog entries, one per device, are
\begin{align}
 F&=[\sx(3),\,\cz(3,4),\,\rz(3,-3.141593),\,\sx(4)],\label{eq:fez}\\
 M&=[\sx(3),\,\rz(3,0.392699),\,\rz(16,3.141593),\,\cz(3,16)].
 \label{eq:mar}
\end{align}
Consider $F$ followed by a barrier and $M$. A compiler can move the
rotation in $F$ before its CZ, or move the CZ in $M$ before both
rotations. In either case diagonal matrices commute. When the host
selects Fez, however, only the first exchange reduces the active count.
For Marrakesh only the second does. Figure~\ref{fig:specialization}
shows these outcomes. The device determines the incentive for a move,
not its algebraic justification.

\input{figures/specialization}

\paragraph{Matching.}
Let $C$ have an ordered trace of gates, measurements and barriers on
physical indices. A profile entry $p$ specifies a backend name, a token
sequence $\tau_p$, and a scope $S_p$ given by the union of its operands.
Let $\pi_{S_p}(C)$ retain only events touching $S_p$, in trace order.
We count all contiguous windows of length $|\tau_p|$ in the projection
that match the sequence, including overlaps. Denote this count by
$N_p(C)$. Tokens compare operation kind and ordered physical operands,
even for symmetric gates. The recorded rotation angles use an absolute
tolerance of $10^{-5}$ radians, applied to the binary64 difference.
Matching never changes the stored angle.

An X on qubit 8 between the CZ and rotation in $F$ is invisible to
the matcher. A barrier on qubit 8 is also invisible, but prevents
the optimizer from moving the rotation across it: legality is checked
on the \emph{full} trace. Conversely, the two independent rotations
in $M$ are both visible. Reversing them can remove the projected
match while leaving the operation sequence along each wire unchanged.
We quantify this distinction in Section~\ref{sec:exposure}.

\subsection{Search and acceptance}

For device $d$, let $\catalog_d$ contain the entries whose backend names
match exactly. Write $\mathbf N_d(C)=(N_p(C))_{p\in\catalog_d}$ and
$\Phi_d(C)=\sum_{p\in\catalog_d}N_p(C)$. The default pass accepts $C'$
only when
\begin{equation}
  \bigl(\forall p\in\catalog_d:\ N_p(C')\le N_p(C)\bigr)
  \quad\land\quad \Phi_d(C')<\Phi_d(C).
  \label{eq:accept}
\end{equation}
A hypothetical move from counts $(2,0)$ to $(0,1)$ lowers the total
but introduces an occurrence of the second pattern. The first condition
rejects it. The rule imposes no constraint on inactive profiles.

For each match, the optimizer chooses two positions in its original
trace whose gates share a physical wire. It tries moving the later gate
to just before the earlier one, then the reverse direction if the
endpoints are nonadjacent. It tests the moving gate against every event
it would cross, including the opposite endpoint. Neither a barrier nor a
measurement can be crossed, even on disjoint wires. Wire lifetime
operations and gates with unrecognized native attributes are also fences.
The remaining allowed pairs are listed in Table~\ref{tab:comm}.

\begin{table}[tb]
\centering\small
\caption{Symmetric crossing predicate for movable gates. Control and target
positions are ordered. SX denotes the standard square root of X.}
\label{tab:comm}
\begin{tabularx}{\linewidth}{@{}lX@{}}
\toprule
Condition & Accepted pair\\
\midrule
Disjoint support & Any two movable gates\\
Diagonal & Any two from Z, $R_z$ and CZ\\
Same wire & Two unary gates of the same kind, or X and SX\\
CX with a unary gate & Z or $R_z$ on the control, X or SX on the target\\
Two CX gates & $\mathrm{CX}(c,t)$ and $\mathrm{CX}(d,u)$ with $c\ne u$ and $d\ne t$\\
\bottomrule
\end{tabularx}
\end{table}

Each legal candidate is rescanned against the full active catalog.
The first improvement restarts the search with fresh match positions.
Catalog order, occurrence order and endpoint order thus matter.
The pass stops at zero matches, a round with no improvement, or a
configured budget. A local stopping point may still admit a better
ordering through a temporary increase in the objective. Full rescans
also have a cost: if there are $m$ matches of length at most $k$ in one
round, there are at most $m k(k-1)$ directed endpoint choices before
filtering. Each choice can traverse the whole trace and trigger a rescan.

\subsection{What the transformation preserves}

\begin{proposition}[Physical reordering]
For the default rule on a fixed finite catalog, at most $\Phi_d(C)$
moves are accepted. Each preserves the ideal measured circuit, including
the classical destinations and the residual state of unmeasured wires,
and does not increase any active count.
\end{proposition}
\begin{proof}
Disjoint operators commute by tensor factorization, and diagonal gates
commute in the computational basis. Repeated unary gates are identical
or are diagonal rotations. Since
$\sx=((1+i)I+(1-i)X)/2$, it commutes with X exactly.
Writing a controlled X as
$|0\rangle\langle0|\otimes I+|1\rangle\langle1|\otimes X$
gives the two unary crossing cases. For two CX gates neither target
changes the other control, so both orders apply the same bitwise XORs
to every basis vector, with no phase. Each permitted interval move
factors into these adjacent exchanges. All identities are phase exact.

The fences divide the circuit into unitary regions. Each region has
the same operator before and after a move. At a measurement, each
outcome therefore has the same unnormalized branch state and writes
the same classical bit. Induction over regions gives the same final
classical output and residual state for every input, including when
later writes overwrite earlier ones. Finally Eq.~\eqref{eq:accept}
ensures componentwise nonincrease and decreases a nonnegative integer
by at least one per accepted move. Each round enumerates finitely
many choices, giving termination.
\end{proof}

\paragraph{From the model to the executable.}
The C++ implementation uses LLVM/MLIR 18. The Python adapter snapshots
the source circuit, layout, backend, target and catalog. Its version-2
interchange assigns source IDs to physical gates, barriers and
measurements; it preserves binary64 parameters and phase. The native
dialect represents a wire by a linear sequence of SSA values. On a
clone, the pass rebuilds the selected order by looking up the live value
of each physical operand and replacing it with the corresponding result.
A measurement retires the wire. A barrier records scope without consuming
a value. Inductively, each live entry refers to its most recent producer:
no permitted move crosses an allocation or retirement. The pass verifies
the clone before committing it.

The exporter reads structured instruction records, checks a complete
permutation of source IDs within fence boundaries and checks each ID's
operands, parameter bits and classical destinations. It appends original
instructions to an empty copy of the source, retaining labels, registers,
layout, metadata and phase. The adapter validates the output against
the full target and rescans the returned circuit. A malformed export,
verification failure or count disagreement prevents a successful return.
At the host boundary, the Qiskit physical preservation callback also
checks that the new order can be replayed by commuting crossings.
Structural identity checks alone would not justify swapping two
noncommuting gates. The proposition concerns the specified algorithm,
not a machine-checked proof of the C++ implementation, the SDK or
arbitrary registered callbacks.

\subsection{From a permutation to a schedule}
\label{sec:timing}

A permutation alone cannot require disjoint gates to run at different
times. If the first CZ acts on $(1,2)$ and the second on $(3,4)$,
their wire dependencies allow both to start at time zero in either
order. To express a restriction on their overlap we add a timing
profile to the device provider. It specifies a set $E$ of unordered
pairs of supported CZ edges with four distinct endpoints. Individual
gate error rates do not define this relation.

\paragraph{Composition.}
On a mapped input, we first run \code{qrisk.mitigate} and
\code{target.bind}. We then run \code{sc.schedule} with policy
\code{avoid}, followed by \code{sc.exposure}. Their types are
\[
  \underbrace{\mathsf{Physical}\xrightarrow{\ P\ }\mathsf{Physical}}_
      {\text{same layout, possibly different order}}
  \xrightarrow{\ \mathrm{bind}\ }\mathsf{Bound}
  \xrightarrow{\ C_E\ }\mathsf{Timed}
  \xrightarrow{\ \mathrm{analyze}\ }\mathsf{Timed}.
\]
The last step adds metrics, leaving the program intact. Appending P
after C fails during planning: a timed program does not satisfy P's
input type. Even if P happened to exchange two disjoint gates, a
vector of start times indexed by the old instruction positions would
no longer describe the new trace. To compare two timing policies, the
client can instead reuse the untimed physical output of P.

\paragraph{Scheduling.}
C stores the bound program and one start time per instruction.
It visits the trace in order, maintaining a ready time per wire
and a list of placed CZ intervals. For duration $d_i$ and start
$s_i$ in device ticks, let $I_i=[s_i,s_i+d_i)$. A start must
respect the ready times of all operands and the device alignment.
Under \code{avoid}, a pair of CZ instructions on edges $e_i,e_j$
must satisfy
\[
   \{e_i,e_j\}\in E \quad\Longrightarrow\quad
   I_i\cap I_j=\varnothing .
\]
C rounds the earliest wire-ready time up to an aligned start.
It scans placed intervals by start time, advancing past a conflicting
interval and realigning if necessary. A gap before a previously
placed gate on an independent edge may suffice. Policy \code{asap}
ignores $E$, and \code{serial} forbids every CZ overlap.

\paragraph{Why the check composes.}
The verifier reconstructs wire clocks, checks durations and alignment,
and compares the final CZ intervals independently of the placement
search. Export inserts delays only where the target supports them.
This path requires single-use readout destinations. If both CZ gates
in the example last $d$ ticks and alignment permits $d$, the trace
can retain both gate positions while the second start moves from
zero to $d$. Erasing the inserted delays from the export recovers
the bound instruction sequence: export walks the original operations
once, inserting only waits before each. Thus, in the ideal model
where waits act as identity, the composed circuit inherits P's
semantics. We assess pattern counts on the untimed trace and
conflicts on the timed output. The argument says nothing about
decoherence during a wait or whether the chosen exclusions are
beneficial.

%% file: figures/specialization.tex
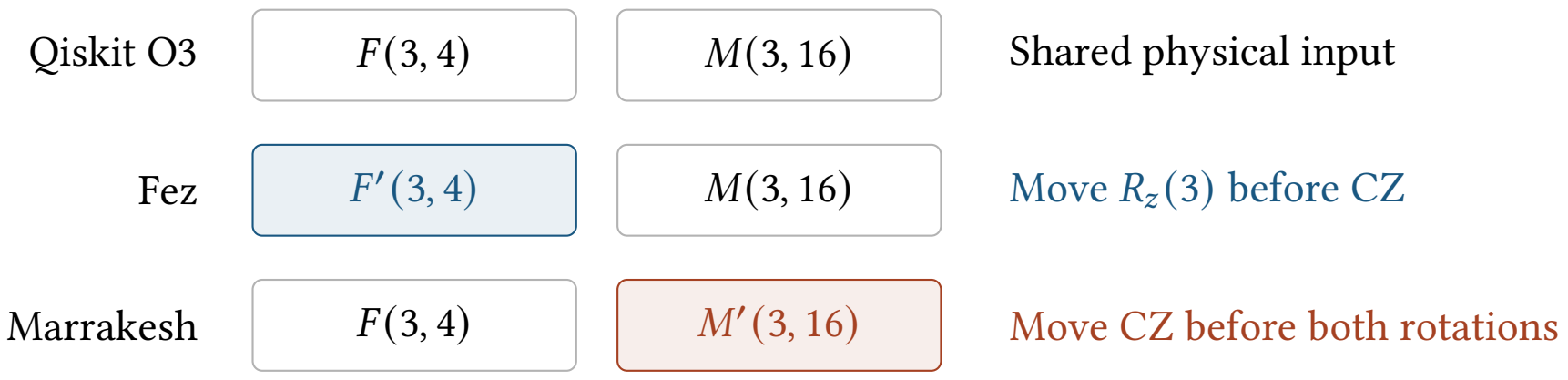
\begin{figure}[t]
\centering
\begin{tikzpicture}[x=1cm,y=1cm,font=\small]
\definecolor{fezblue}{HTML}{195781}
\definecolor{mred}{HTML}{A54122}
\tikzset{frag/.style={minimum width=2.35cm,minimum height=0.66cm,
  rounded corners=2pt,inner sep=2pt,draw=black!30},
  F/.style={frag,draw=fezblue,fill=fezblue!9,text=fezblue},
  M/.style={frag,draw=mred,fill=mred!9,text=mred}}
\node[anchor=east] at (0,1.3) {Qiskit O3};
\node[frag] at (1.45,1.3) {$F(3,4)$};
\node[frag] at (4.1,1.3) {$M(3,16)$};
\node[anchor=west] at (5.65,1.3) {Shared physical input};
\node[anchor=east] at (0,.32) {Fez};
\node[F] at (1.45,.32) {$F'(3,4)$};
\node[frag] at (4.1,.32) {$M(3,16)$};
\node[anchor=west,text=fezblue] at (5.65,.32) {Move $R_z(3)$ before CZ};
\node[anchor=east] at (0,-.66) {Marrakesh};
\node[frag] at (1.45,-.66) {$F(3,4)$};
\node[M] at (4.1,-.66) {$M'(3,16)$};
\node[anchor=west,text=mred] at (5.65,-.66) {Move CZ before both rotations};
\end{tikzpicture}
\caption{One physical input and two specializations. Each row shows
the same pair of fragments in program order. A prime denotes a reordered
fragment. Barriers and the common measurement suffix are omitted.
Both device targets admit both original fragments.}
\label{fig:specialization}
\Description{Fez changes the first fragment on qubits 3 and 4. Marrakesh changes only the second fragment on qubits 3 and 16.}
\end{figure}

%% file: evaluation.tex
\section{Evaluation}
\label{sec:eval}

We evaluate the infrastructure at three boundaries. \textbf{RQ1}
asks what developers change to add or evolve a hardware model.
\textbf{RQ2} asks which extension faults reach the output and how
much the host costs. \textbf{RQ3} asks whether changing the profile
changes compilation, then whether the resulting choices improve
physical outcomes. Only RQ3 includes executions on quantum hardware.
The native reordering experiments predate the general Python registry;
we report their original revisions and keep their results separate
from the host experiments.

\subsection{RQ1: What must change to add and evolve a hardware model?}
\label{sec:host}

\paragraph{Adding a model.}
We froze the planner at \code{cb7d64f39a03}. A shared logical entry
point accepts static circuits of H, X, $R_z$, CX and CZ gates followed
by terminal measurements. Three plugins choose different representations
after that entry point. A superconducting bridge delegates mapping to
Qiskit and binds the result to the device; the ion plugin assigns
physical ions and synthesizes native rotations and ZZ gates; the
atom plugin places atoms and constructs a sequence of moves and gates.
None changes the planner. The two JSON formats are offline models,
not submission formats for vendor services.

\begin{table}[tb]
\centering\small
\caption{First implementations at \code{c475dcc3acd9}. Plugin size includes
model-specific logic. For the second superconducting snapshot we changed
only the device selected in the recipe. Error is the largest absolute
entrywise discrepancy after phase alignment.}
\label{tab:models}
\begin{tabular}{@{}lrrr@{}}
\toprule
Physical model & Plugin SLOC & Checks passed & Maximum error\\
\midrule
Superconducting (FakeFez) & 41 & 24/24 & $6.27\times10^{-16}$\\
Trapped ion & 198 & 24/24 & $1.71\times10^{-15}$\\
Neutral atom & 272 & 24/24 & $5.55\times10^{-16}$\\
Superconducting (FakeMarrakesh) & shared & 24/24 & $6.27\times10^{-16}$\\
\bottomrule
\end{tabular}
\end{table}

The bridge reuses a 188-line Qiskit adapter; all three plugins
share the 56-line logical representation. To test an extension outside
the host, we also registered an L2 edge index. On a three-wire chain
and a fully connected target it returned the same circuit and layout
as the standard QPY path. Removing a required analysis failed at
planning; deleting an edge from the index failed during verification.

\paragraph{Paired inputs and oracle.}
We used four generated families (GHZ, line, star and random
interactions), each at widths $(2,3,4,5,6,6)$, with reversed classical
readout. The ion model exposes six of seven positions; the atom
array has six storage and four interaction sites. We mapped the
superconducting inputs with Qiskit 2.5.2, optimization level 1 and
seed 17 on IBM Runtime 0.47.0 snapshots. No pattern rewrite ran here.

For source operator $U$ and decoded physical operator $V$, let $J_L$
embed the logical input under layout $L$, initializing other wires to
zero. We require
\[
 A=VJ_{L_{\rm in}},\quad B=J_{L_{\rm out}}U,\qquad
 \max_{i,j}|A_{ij}-e^{i\arg\operatorname{tr}(B^\dagger A)}B_{ij}|
 \leq 10^{-8}.
\]
We use unit phase for zero overlap and keep all output rows to detect
ancilla leakage. We separately check each classical destination. The
oracle is exponential in active width; at most six wires were active
here. All primary outputs passed after serialization, as did the
second snapshot (Table~\ref{tab:models}). A valid but incorrect ZZ
angle passed local legality and failed this oracle. Conversely, the
atom verifier rejected a path through a spectator, a collision the
operator test alone cannot detect.

\paragraph{Separating algorithm code from integration.}
We ran the same ion and atom algorithms in two configurable hosts.
Our Qiskit adapter uses \texttt{MultiStagePassManager} and implements
the recipe checks for these workflows. A fixed Qiskit alternative took 42 lines
but did not support the same configuration choices. All three emitted
identical bytes for the 48 model--input pairs. The configurable hosts
also accepted six valid stopping points and rejected fourteen invalid
configurations. We compare these two hosts in the remaining study.

\begin{table}[tb]
\centering\small
\caption{Integration size as requirements change. We count nonblank
Python lines excluding standalone strings and comment-only lines.
The two V3 rows are alternative Qiskit implementations of the same
behavior. V4 and V5 extend the smaller one.}
\label{tab:rq-cross}
\begin{tabular}{@{}lrr@{}}
\toprule
Requirement & MLIRQ & Qiskit adapter\\
\midrule
V0: Configurable ion and atom models & 57 & 59\\
V1: Index atom moves & 65 & 70\\
V2: Eliminate immediate return trips & 67 & 74\\
V3: Limit moves per atom & 73 & 103\\
V3: Table-driven Qiskit alternative & 73 & 97\\
V4: Limit ZZ load on specified ions & 82 & 106\\
V5: Schedule mapped superconducting circuits & 95 & 121\\
\bottomrule
\end{tabular}
\end{table}

\paragraph{Evolving the models.}
Consider consecutive CZ gates on pairs $(a,b)$ and $(a,c)$. If atom
$a$ returns to storage only to depart immediately for the same site,
both moves are redundant. V1 indexed each atom's moves. V2 removed
contiguous inverse trips only when no gate, move or idle interval
intervened, then rebuilt the index and replayed the schedule.
V3 imposed a movement bound. The checker needs a fresh count after
the rewrite. MLIRQ already invalidates analyses on transformation;
the Qiskit adapter added freshness tracking. The common rewrite reduced
312 moves to 284 on the 24 inputs, changing five star circuits. At
four moves per atom, 23 inputs met the bound, up from 19.

V4 remapped high-degree logical qubits away from designated ions.
We recounted emitted ZZ gates and enumerated injective layouts to
check the minimum peak load. With the first two ions in the default
assignment (4 and 0) designated, 24 inputs met a one-gate bound per
designated ion after remapping, up from four. With the last two
(5 and 6) designated, the number rose from 19 to 24. This redistributes
the same ZZ gates. Neither profile is a vendor calibration.

V5 entered after Qiskit mapping on sites 0 through 5 of FakeFez.
We imposed a synthetic rule forbidding simultaneous CZ gates on
disjoint edges separated by one link. A separate timing record
delays conflicts and their dependents without modifying the QPY
payload. Only one original circuit violated the rule. Resolving
the overlap added 27 ticks of 4\,ns each. On six separate constructed
controls, removing 12 overlaps raised total modeled completion time
from 2664 to 2856 ticks. These are scheduling tradeoffs, not fidelity
estimates. At V5 the adapters agreed on 276 paired outputs and 1,224
admission decisions across workflows and bounds. These comparisons
reuse inputs; they are not independent samples.

\paragraph{Integration cost.}
Table~\ref{tab:rq-cross} excludes the existing 191-line MLIRQ planner,
the Qiskit SDK, 498 shared model lines, and the 58, 45 and 113 lines
of shared motion, ion and timing logic. V0 through V3 added 16 versus
44 lines. Replacing the Qiskit implementation with a transition table
reduced its V3 size by six lines without changing any result. From
that point the two extensions added 22 versus 24 lines and 321 versus
302 Python tokens. Neither core needed editing. Most of the final
size difference therefore predates V4. This history demonstrates
reuse but does not establish a general reduction in development time.

\paragraph{Answer to RQ1.}
New physical decisions required new representations and verifiers,
whereas switching the superconducting snapshot required only a
recipe change. The planning rules remained fixed in both cases.

\subsection{RQ2: Which faults does the host contain, and at what cost?}
\label{sec:rq-extension-safety}

\subsubsection{Fault injection}
An analysis that counts gates has no reason to change where a
measurement writes its result. Yet if the analysis and a subsequent
pass share a mutable program, an accidental write can change the
compiled circuit even when the analysis returns the correct count.
We ask which faults the two hosts reject, which they contain without
reporting an error, and which remain visible in the output.

\paragraph{Method.}
We used the two V5 adapters from Table~\ref{tab:rq-cross} without
changing their validators. We first constructed seven invalid
recipes per architecture. They omitted a required analysis, used a
stale result, consumed the wrong IR, invoked a pass for another
architecture, specified a negative bound, requested the wrong output
type, or named the wrong device. We counted each recipe once per
host because planning requires no input circuit.

For execution, we ran the original 24 circuits on each of the three
models. We substituted one faulty callback at a time in the shared
algorithms. Each injection had to execute exactly once. For a malformed
transform result we counted only the expected validation error as a
rejection. An unrelated exception aborted the experiment. For returned
programs we checked saved outputs outside both hosts, comparing the
logical operator up to global phase, classical destinations under the
physical layout, and resource use. The timing check also replayed
instruction dependencies and durations. We counted an analysis write
as isolated only if the host completed normally and returned the
same bytes as the clean run.

\begin{table}[htb]
\centering\small
\caption{Outcomes on the same injected faults. Each fraction counts
the outcome named in its row. Planning cases are independent of circuit
data. Runtime cases reuse the same 24 circuits across three models.}
\label{tab:rq-extension-safety}
\begin{tabular}{@{}lrr@{}}
\toprule
Outcome & MLIRQ & Qiskit adapter \\
\midrule
Invalid recipes rejected before execution & 21/21 & 21/21 \\
Invalid device bindings or resources rejected & 144/144 & 144/144 \\
Incorrect gate returned & 72/72 & 72/72 \\
Swapped readout returned & 72/72 & 72/72 \\
Over-budget program admitted & 49/49 & 49/49 \\
Analysis write isolated & 72/72 & 0/72 \\
\bottomrule
\end{tabular}
\end{table}

\paragraph{What the validators caught.}
Both hosts rejected the same configuration and structural faults
(Table~\ref{tab:rq-extension-safety}). The structural cases changed
the device revision or introduced an occupied move destination,
a repeated operand in a ZZ gate, or an incorrect instruction duration.
Both hosts used the same physical validators. They also accepted
the same legal but incorrect transformations: replacing an H with X
in an atom schedule, halving a ZZ angle on ions, or replacing
$\sqrt{X}$ with X in the superconducting circuit. In the last case
we regenerated the timing record for the changed circuit, so its
digest and durations remained consistent. Swapping two classical
destinations likewise preserved local legality. Only the external
checks exposed these errors.

\paragraph{A fresh result can still be wrong.}
We disabled the optional optimization and set the resource limit to
zero. Recounting resources from the emitted programs identified
24 atom, 24 ion and one superconducting case that exceeded the bound.
Both clean pipelines rejected all 49. When the analysis returned zero,
both admitted all 49. The remaining 23 superconducting schedules
already had zero conflicts, so they served as negative controls.
A dependency check establishes that an analysis ran after the last
rewrite. It cannot establish that the analysis computed the right value.

\paragraph{What isolation changes.}
We next returned the correct counts but let the analysis modify its
input. On atoms and ions it swapped two measurement destinations; on
the superconducting model it extended a measurement by one tick.
For example, in the two-qubit ion circuit \texttt{ghz-0}, physical ions
3 and 2 should write to classical bits 1 and 0, respectively. The
Qiskit adapter emitted writes to bits 0 and 1. MLIRQ ran the analysis
on a snapshot, so the writes did not propagate. It issued no diagnostic.
Passing a deep copy to the faulty analysis in the Qiskit adapter also
preserved all 72 clean outputs. Thus the observed difference follows
from the treatment of mutable inputs in these adapters. It does not
establish a limitation of Qiskit or give a defect rate for real
extensions.

\subsubsection{How much does isolation cost?}
\label{sec:host-overhead}
We timed the same three Python pipelines on the 24 original circuits.
For each circuit we compared four configurations: the two unmodified
adapters, MLIRQ with the input copy omitted for the resource counter
alone, and the Qiskit adapter with that copy added. We left the rest of
each pipeline intact. In particular, the MLIRQ variant still copies
inputs to other callbacks. The superconducting pipeline starts from
the same mapped QPY in all four configurations. These measurements
exclude upstream transpilation, the native MLIR pass and device time.

\paragraph{Protocol.}
We used Python 3.12.16, Qiskit 2.5.2 and NumPy 2.5.5 on Linux,
pinning the worker to one logical CPU on an AMD EPYC 9V74.
We timed plan construction separately. After one warmup we measured
12 executions per prebuilt plan, balancing the order of the four
configurations in randomized blocks of four. We timed the host's own
validation, pass execution and output construction. Archival and the
external oracle ran outside the timer. In a separate invocation we
recorded peak allocations visible to Python's \texttt{tracemalloc}.
This excludes the prebuilt plan, existing input and untracked native
allocations, so it is not total process memory.

\begin{table}[tb]
\centering\small
\caption{Cost on the original circuits. Q denotes the Qiskit adapter
and M denotes MLIRQ. We take the median time per circuit, then the
median across circuits. We compute each M/Q ratio and the time saved
by omitting the counter copy ($\Delta$) within a circuit before taking
medians. Peaks are medians of separately traced runs.}
\label{tab:host-overhead}
\begin{tabular}{@{}lrrrrrr@{}}
\toprule
& \multicolumn{2}{c}{Time (ms)} & & \multicolumn{2}{c}{Peak (KiB)} & \\
\cmidrule(lr){2-3}\cmidrule(lr){5-6}
Model & Q & M & M/Q & Q & M & $\Delta$ (ms)\\
\midrule
Trapped ion & 0.73 & 1.89 & 2.59 & 52.6 & 107.0 & 0.024\\
Neutral atom & 1.77 & 5.09 & 2.87 & 70.4 & 106.7 & 0.167\\
Superconducting & 1.78 & 8.55 & 4.61 & 69.0 & 163.2 & 0.162\\
\bottomrule
\end{tabular}
\end{table}

\paragraph{Cost of one count.}
The median paired overhead was 1.17, 3.29 and 6.57\,ms for ions,
atoms and superconducting circuits, respectively
(Table~\ref{tab:host-overhead}). Omitting the counter's input copy
saved a median 1.2\%, 3.3\% and 1.8\% of MLIRQ time. These small
differences were noisy: for ions only 14 of 24 circuits became faster.
This copy alone explains little of the observed gap. Plan construction
took 0.13, 0.15 and 1.23\,ms for MLIRQ and at most 0.022\,ms for the
Qiskit adapter on the three original recipes (medians).

\begin{figure}[tb]
\centering
\includegraphics[width=\linewidth]{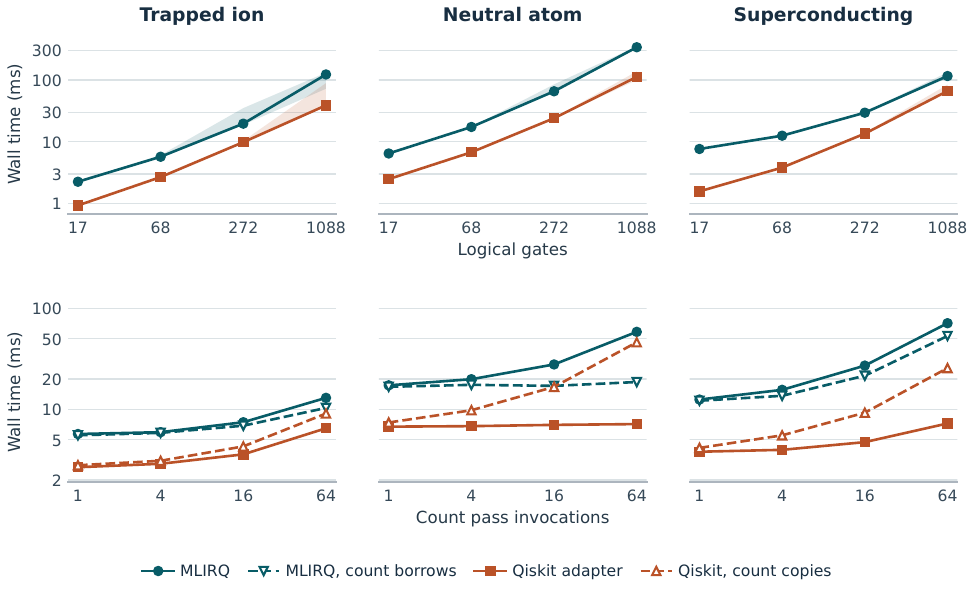}
\caption{Execution time on six wires (logarithmic axes). Top: one count
as circuit length grows; shading spans the middle half of the 12 trials.
Bottom: repeated counts on the same 68-gate circuit. Dashed curves
change only the counter's access to its input.}
\label{fig:host-cost}
\Description{Three panels per row compare ion, neutral-atom and
superconducting workflows. Increasing gate count raises both hosts'
times. At 64 count calls, copying has the largest absolute effect on
the atom schedule.}
\end{figure}

\paragraph{Growing the circuit or the pipeline.}
We held width at six and repeated a block of six H gates, six $R_z$
rotations and five neighboring CZ gates 1, 4, 16 or 64 times before
readout. At 1,088 logical gates, MLIRQ took 123, 339 and 116\,ms
in the same model order. In a second run with automatic cyclic garbage
collection disabled, those times were 67, 255 and 114\,ms. Across the
original circuits the median M/Q ratios in that run were 2.50, 2.68
and 4.72. The relative ordering persisted, but individual large-circuit
times were sensitive to runtime conditions.

We then held the circuit at four blocks and invoked the same count
1, 4, 16 or 64 times, checking the actual callback count during warmup.
At 64 invocations, omitting the copy saved 2.7, 39.9 and 18.0\,ms.
Adding it to the Qiskit adapter cost 2.6, 39.1 and 18.4\,ms
(Figure~\ref{fig:host-cost}). The atom counter reads an index, but
its snapshot copies the underlying schedule as well. This stress test
identifies a cost of repeatedly exposing a large mutable representation
to a small analysis. It does not model 64 distinct optimizations.
The two sweeps share one configuration. All four variants agreed
on every timed output in all 93 model--input--pipeline combinations
in each run, and the saved reference outputs passed the external checks.

\paragraph{Answer to RQ2.}
A snapshot kept unintended analysis writes out of the output.
It did not guarantee a correct analysis result or a semantics-preserving
rewrite. Median paired execution overhead ranged from 1.17 to 6.57\,ms
on the original circuits; omitting only the counter copy left most
of that overhead in place.

\subsection{RQ3: What does device specialization achieve?}
\label{sec:device-effect}
We first hold the physical program fixed to test target selection.
We then compose the reorderer with a scheduler using supplied exclusion
pairs. Neither test requires a QPU. Two separate hardware studies ask
whether the preferences themselves have empirical support:
\begin{itemize}
\item \emph{Reordering.} For 40 constructed two-wire inputs on Fez
and Marrakesh, we compare four methods in the same job, twice per
input on each of two dates. We measure distance to the ideal output
distribution.
\item \emph{Scheduling.} For each of three edge pairs on Fez and
Kingston, we compare four timing variants of twelve randomized mirror
circuits. We measure the probability of returning the expected string.
This screen does not execute the workloads from the first study.
\end{itemize}

\subsubsection{Switching the target on a fixed input}
\label{sec:switch}
\paragraph{Device profiles.}
Of the three catalog entries, we use the Fez and Marrakesh entries
in Eqs.~\eqref{eq:fez} and~\eqref{eq:mar}. Each comes from a
single report dated June 17, 2026. Our later CZ screen uses Kingston
as a processor but does not test its catalog entry.
We keep the recorded decimal angles and physical positions, with no
search for better-performing placements. The scoped matcher uses
the catalog's $10^{-5}$ angle tolerance. The comparison uses the pinned
\qrisk timeline matcher with parameter matching enabled and its own
token normalization.

\paragraph{Design.}
Consider a circuit containing one Fez sequence $F$ and one Marrakesh
sequence $M$. We want the Fez compilation to change $F$ and the
Marrakesh compilation to change $M$. Merely finding fewer matches on
two different circuits cannot demonstrate this behavior: a compiler
that indiscriminately disrupts every known pattern could pass that test.
We therefore fix one physical circuit and count both profiles on each
output. Only one profile is active during a given compilation.
Counting the other profile afterwards is a diagnostic; the acceptance
rule does not generally guarantee preservation of inactive patterns.

We use the offline Qiskit targets for Fez and Marrakesh, which each
support both required edges. We compile complete three-wire programs
at optimization level 3 with transpiler seed 17 and initial layout
$(3,4,16)$. The inputs are constructed to exercise target selection.
Each program contains $n\in\{1,2,4,8,16\}$ repetitions of a block.
We vary the block as follows: $F$ only, $M$ only, both in sequence,
both with a layout of $(3,16,4)$, both with the two rotations on
qubit 3 shifted by $0.01$ radians, or both without barriers.
In the first five families a barrier on the three wires follows
each fragment. Every program ends with $\sx(3)$ and measurements.
We apply no edits after Qiskit compilation.

\paragraph{Paired compilation.}
The two Qiskit targets produced identical instruction traces for all
30 programs, including parameters and physical and classical operands.
For each program we take the first physical output, check that it is
legal for both targets, and pass that same object to \sys twice.
Only the backend identifier and corresponding \texttt{Target} change;
the catalog, input, and search policy are fixed. Each call to the
native compiler returns a Qiskit circuit. We inspect the returned
instructions, not the byte encoding of the serialized file.

\begin{table}[htb]
\caption{Target switch on the same physical input. Each pair
$(f,m)$ counts Fez and Marrakesh occurrences in that order, summed
over five sizes. Each output column represents a separate compilation
of the input column. The inactive count is measured after export.}
\label{tab:switch}
\centering
\begin{tabular}{@{}lrrr@{}}
\toprule
Program family & Qiskit O3 & \sys for Fez & \sys for Marrakesh \\
\midrule
$F$ only & $(31,0)$ & $(0,0)$ & $(31,0)$\\
$M$ only & $(0,31)$ & $(0,31)$ & $(0,0)$\\
$F$ and $M$ & $(31,31)$ & $(0,31)$ & $(31,0)$\\
Swapped placement & $(0,0)$ & $(0,0)$ & $(0,0)$\\
Shifted angles & $(0,0)$ & $(0,0)$ & $(0,0)$\\
Without barriers & $(0,1)$ & $(0,1)$ & $(0,0)$\\
\bottomrule
\end{tabular}
\end{table}

\paragraph{Results.}
The third row of Table~\ref{tab:switch} isolates device specialization.
All five mixed programs produce distinct outputs for the two targets.
Over these programs, the Fez compilation eliminates all 31 Fez
occurrences and retains all 31 Marrakesh occurrences. Switching to
Marrakesh reverses the decision. The first two rows further show that
a valid opportunity for another backend does not trigger a rewrite.
The placement and angle controls produce no changes. Without barriers
Qiskit itself alters the fragments: just one scoped match survives,
for Marrakesh at $n=1$. Source-level repetitions therefore cannot
substitute for counting the input to the pass.

Of the 60 input--target combinations, 21 contain an active match.
\sys removes all 125 active occurrences in these calls. The remaining
39 calls return the original instruction order. No inactive count
changes. Comparing full instruction traces also confirms that the
inactive fragments in all five mixed inputs retain their original order. All outputs retain the instruction multiset and pass target
validation, a final rescan, and numerical equivalence on the active
wires. These results demonstrate selective compilation for the given
profiles. They do not estimate the frequency of such opportunities in
ordinary programs.

\subsubsection{Combining physical reordering with a scheduling constraint}
\label{sec:rq3-scheduling}

Can a second extension control which gates execute concurrently
while retaining the first pass's result? We instantiate the scheduler
from Section~\ref{sec:timing} with two \emph{synthetic} exclusion pairs.
The Fez model excludes concurrent CZ gates on $(1,2)$ and $(3,4)$;
the Marrakesh model pairs $(1,2)$ with $(3,16)$ instead. Connectivity
and durations come from recorded targets. Neither exclusion is a
measurement of crosstalk.

We reloaded the exported QPY files, compared the ideal operators
and classical destinations with those of the inputs, and independently
recomputed start times with Qiskit's ASAP scheduling analysis. We
counted a conflict only for a positive-duration intersection.

\paragraph{Workloads and comparisons.}
For each device and date we projected the saved target onto physical
sites 0 through 16. We compared ASAP scheduling, P alone, C alone,
P followed by C, serialization of all CZ gates, and C with the other
device's exclusion pair. The last comparison changes only the pair:
we retain the local durations and score the result under the original
rule. We report each workload separately. All 1,896 outputs (79 inputs, six variants and four device--date
snapshots) passed the replay checks. The two dates yielded identical
case-level metrics, so we report one copy.

\begin{table}[tb]
\centering\small
\caption{Conflicts and total modeled completion time, including
readout, over each group. Swap uses the other exclusion pair.
Serial disallows all concurrent CZ gates. Each tick is 4\,ns.}
\label{tab:rq3-scheduling}
\begin{tabular}{@{}lrrrrrrr@{}}
\toprule
& & \multicolumn{3}{c}{Conflicts} & \multicolumn{3}{c}{Time (ticks)}\\
\cmidrule(lr){3-5}\cmidrule(lr){6-8}
Group & Exposed & ASAP & Swap & C & ASAP & C & Serial\\
\midrule
Mixed, Fez & 5/5 & 39 & 31 & 0 & 3717 & 4370 & 6509\\
Mixed, Marrakesh & 5/5 & 33 & 31 & 0 & 5384 & 5469 & 7712\\
MaxCut, Fez & 3/45 & 14 & 14 & 0 & 30765 & 31063 & 35235\\
MaxCut, Marrakesh & 3/45 & 14 & 14 & 0 & 45192 & 45275 & 47489\\
\bottomrule
\end{tabular}
\end{table}

\paragraph{Composition.}
We added independent CZ streams on $(1,2)$ and $(8,9)$ to the five
mixed target-switch inputs. The offline replay used the previously
compiled QRisk blocks. A separate native integration test reproduced
their instruction sequences on the augmented inputs. On each device,
P removed all 31 active pattern occurrences without changing the
conflict count. C alone removed all specified conflicts and retained
all 31 occurrences. Together the passes removed both at the same
modeled cost as C alone (Table~\ref{tab:rq3-scheduling}). Relative to ASAP, the combined schedule added 653 ticks on Fez
and 85 on Marrakesh across the five inputs. It saved 2,139 and
2,243 ticks relative to full serialization, respectively. P added
no further timing benefit.
Moving the first stream to $(10,11)$ gave five controls per device
with no original conflicts. None of the 24 ordinary inputs compiled
by Qiskit at level 3 without a forced layout triggered either rule
on its target.

\paragraph{Where specialization helps.}
We also compiled a four-vertex MaxCut QAOA circuit at depths 1, 2
and 4 on every simple four-site path in the projected topology,
counting each path once up to reversal. Of the 15 placements, just
one per device exposed a conflict, at all three depths. Swapping
profiles left all 14 conflicts intact. On the exposed paths C cost
exactly as much time as full CZ serialization: only the two outer
edges can execute concurrently. The aggregate savings came entirely
from preserving parallelism on the other 42 cases. These measurements
establish that a compiler extension can enforce a selective timing
constraint. Whether that constraint improves accuracy requires
independent device characterization and physical execution.

\subsubsection{Rewriting the hardware test circuits}
\label{sec:exposure}

We compare the default rewrite with two alternative passes. Here we use the circuits prepared for the hardware campaign,
a separate set from the target-switch experiment. They expose the selected pattern at
known multiplicities without barriers inside the measured circuits.

\paragraph{Constructed exposure.}
For each device, we compile a two-wire prefix and suffix separately
using Qiskit optimization level 3, the corresponding offline backend,
and a fixed initial layout on the pattern wires. Each context applies
independent random $R_y$ and $R_z$ rotations to each wire followed by
a $\cz$. We concatenate the two contexts
around one, two or four copies of the recorded motif, then measure both
wires. Each multiplicity occurs in five different contexts. Generator
seeds run from 1000 to 1014; the suffix uses an offset of 10000.
We also use the first five contexts to construct equivalent controls
by reversing the first distinct, commuting adjacent pair inside each
copy. We use the same 15 positives and five controls per device
in both windows. The unmodified baseline, labeled Qiskit,
includes the injected fragment. It is not the output of transpiling
the entire circuit from a logical benchmark. This experiment tests an
intervention conditional on exposure, not prevalence.

\paragraph{Methods and pairing.}
We compare the input, \sys, the upstream \qrisk reduction routine
(one catalog sweep, at most 500 steps per pattern), and a randomized
pass (1000 adjacent-pair attempts with a phase-sensitive matrix check
at tolerance $10^{-12}$). All four use the same physical input for
each case.

\begin{table}[htb]
\caption{Static counts on the fixed circuit set. Each entry gives
projected-trace / \qrisk timeline occurrences. A control is defined by
the projected-trace criterion only. Repeated executions are not counted.}
\label{tab:counts}
\centering
\begin{tabular}{@{}llrrrr@{}}
\toprule
Device & Inputs & Qiskit & \sys & \qrisk pass & Random \\
\midrule
Fez & 15 positives & 35/35 & 0/0 & 0/0 & 5/23\\
Marrakesh & 15 positives & 35/35 & 0/0 & 0/0 & 3/9\\
Fez & 5 controls & 0/0 & 0/0 & 0/0 & 3/5\\
Marrakesh & 5 controls & 0/10 & 0/10 & 0/0 & 1/3\\
\bottomrule
\end{tabular}
\end{table}

We rescan the saved circuits rather than relying on the optimizers'
self-reports. Table~\ref{tab:counts} separates the two definitions of
a match. On every positive, both detectors agree on the input count
and on elimination by either targeted pass. Random reordering can
reduce counts but can also introduce matches into controls. The
gap between its two counts illustrates why evaluating a transformation
only with its own detector can be misleading.

\paragraph{A concrete disagreement.}
In the Marrakesh controls, the two rotations appear in reverse order: $\rz(16,3.141593)$ precedes
$\rz(3,0.392699)$. These gates operate on different wires. The
projected trace changes, but the sequence seen along either wire is
unchanged. In particular, the gate on qubit 3 still follows $\sx(3)$
and precedes the shared $\cz$, and the gate on qubit 16 still precedes
the same $\cz$. The timeline matcher therefore recognizes all
$1+2+4+1+2=10$ copies. We retain these cases as unchanged-input
comparisons for \sys, and exclude them from claims about the absence
of a \qrisk match. This disagreement concerns the controls; it cannot
explain away the elimination observed on the positives.

\paragraph{Search and circuit cost.}
Across the 30 positives, the first preparation of the corpus required
280 candidate examinations and 70 accepted moves. All gate multisets
were preserved. On Fez, \sys increased Qiskit depth by one in 13 of
15 cases; the other two and all 15 Marrakesh depths were unchanged.
For the first preparation, median elapsed time inside the combined API
over each device's 20 cases was 146\,ms (Fez) and 148\,ms (Marrakesh).
These are small-instance measurements, including conversion and native
invocation. They do not establish a scaling law or speedup.

\paragraph{Semantic and interface checks.}
For every stored QPY file we check the plan's SHA-256 digest and
physical support. We independently recompute the ideal distribution
from the input, and compare each method to the input on the two active
wires. Checks include the phase-sensitive unitary of the gate prefix,
the ideal zero-input distribution, and one Choi block per classical
outcome for the measured instrument. We also compare layout, registers,
metadata, name, and global phase. We require each numerical error to be
below $10^{-10}$. The small support makes these comparisons feasible;
they do not scale to general hardware widths. The pass report separately
records the post-export target check and final rescan.

All 240 comparisons of transformed outputs to inputs across both windows pass the numerical
and metadata checks, with maximum numerical discrepancy below
$10^{-14}$. All 80 \sys reports confirm target support and agreement
between native and exported counts.

\paragraph{A timing diagnostic.}
The transformations change where $\rz$ occurs relative to $\cz$.
For instance, in the first positive on Fez the rotation moves from
after to before $\cz$; in the first Marrakesh positive the $\cz$ moves
before both rotations. To test the timing implications, we replay
each case against every saved submission snapshot for its backend
and window. A gate starts when all its operands are available and
occupies them for its recorded target duration. We compare the
multiset of positive-duration events (gate, ordered wires, start,
duration) with that of the input. This diagnostic ignores alignment,
frame state, and any additional scheduling constraints.

All 20 submission snapshots in this study assign zero duration to $\rz$ on
the relevant wires. After projecting out those rotations, the
per-wire sequences of all positives are unchanged. In all 300 positive-input replays of \sys across both dates,
the positive-duration events and the makespan coincide with those of
the input, even for cases with increased depth.

Our model compares instructions at the service boundary. Equality of
its event lists does not establish pulse equality: a change in frame
or a downstream rewrite could matter without a change in makespan.
Conversely, a large change in the syntactic count is compatible with
a weak physical intervention.

\subsubsection{Execution on IBM Fez and Marrakesh}
\label{sec:hardware}

\paragraph{Execution protocol.}
We ran the paired inputs and outputs on their intended processors.
A job contains one 4096-shot sample per method in a seeded
permutation. Each case has two jobs per window. Hardware runs use
IBM Runtime with dynamical decoupling and gate and measurement twirling
disabled. The runner rechecks support against the live target before
submission. We analyze saved inputs to the service; we cannot inspect a
complete server-side pulse trace.

\paragraph{Hardware metric.}
For circuit $i$, method $m$, window $w$, and repeat $r$, let $P_i$ be
the exact ideal measured distribution and $\widehat P_{imwr}$ the
observed frequencies. We use a paired difference in total variation distance:
\begin{align}
 D_{imwr}&=\tfrac12\sum_x|\widehat P_{imwr}(x)-P_i(x)|,\\
 \Delta_{imw}&=\tfrac12\sum_{r=1}^2
     (D_{i,\mathrm{Qiskit},w,r}-D_{imwr}).
\end{align}
Positive values indicate lower total variation distance (TVD).
We first average paired differences within a circuit, then average the
same circuit across windows, giving each circuit equal weight. We keep
backends and controls separate. Descriptive 95\% percentile intervals
use 50,000 bootstrap resamples (seed 20261213) of circuit identifiers within a device
and stratum, retaining both windows and all repetitions of a sampled
identifier. These intervals describe sensitivity to the mix of tested
contexts, conditional on the two windows. They cannot quantify
variation across future calibrations. We report both windows because
the decision to repeat followed inspection of the first window.

The 160 jobs ran on December 4 and 14, 2026 (UTC), giving us
640 method samples and 2,621,440 shots. Every count vector sums to
4096, and TVDs recomputed from counts agree with the saved values
within $10^{-12}$. All 40 input file hashes agree across windows.
The seeded method order repeats for each corresponding job, so an
order effect could recur. Across the 160 case--method combinations,
54 serialized files differ between windows, but all ordered gate,
parameter, physical and classical operand signatures agree.

\begin{table}[htb]
\caption{TVD on positives, in thousandths. Lower TVD is better.
$\Delta$ is input minus \sys; positive favors \sys.
Intervals resample the same 15 circuits within each backend.
Wins count strictly positive circuit-level differences.}
\label{tab:hardware}
\centering\small
\begin{tabular}{@{}llrrrrr@{}}
\toprule
Device & Window & Qiskit & \sys & $\Delta$ & 95\% interval & Wins\\
\midrule
Fez & W1 & $30.60$ & $34.19$ & $-3.58$ & $[-5.88,-0.90]$ & 3/15 \\
Fez & W2 & $34.97$ & $32.64$ & $+2.33$ & $[-0.43,+5.02]$ & 10/15 \\
Fez & Both & $32.79$ & $33.41$ & $-0.62$ & $[-2.59,+1.30]$ & 7/15 \\
\midrule
Marrakesh & W1 & $27.18$ & $26.81$ & $+0.36$ & $[-2.36,+2.99]$ & 8/15 \\
Marrakesh & W2 & $26.27$ & $28.62$ & $-2.35$ & $[-5.00,+0.12]$ & 6/15 \\
Marrakesh & Both & $26.72$ & $27.72$ & $-1.00$ & $[-2.41,+0.39]$ & 6/15 \\
\bottomrule
\end{tabular}
\end{table}

\begin{figure}[htb]
\centering
\includegraphics[width=.98\linewidth]{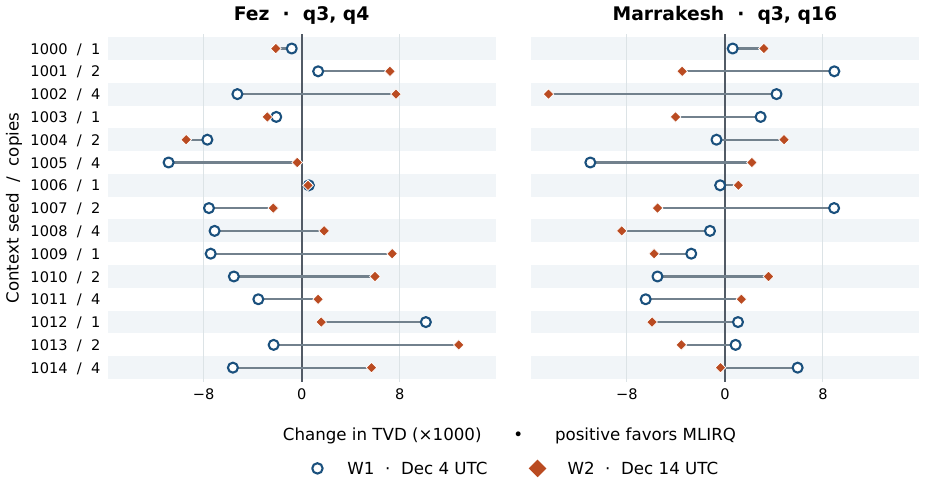}
\caption{Within-job improvement averaged over the two repeats of
each positive. Each line joins the two windows for a single circuit.
Lines crossing zero indicate a reversal of direction. Rows share
a seed across devices, but the hardware and motifs differ.}
\label{fig:paired}
\Description{Paired changes in total variation distance for fifteen circuits per processor. Seven Fez pairs and twelve Marrakesh pairs change sign between measurement dates.}
\end{figure}

\begin{table}[htb]
\caption{Mean change from the unmodified input in thousandths of TVD.
The first three columns of changes are for positives. The last
compares two executions of the same instruction order on controls;
it is a diagnostic, not a correction to the treatment effect.}
\label{tab:comparators}
\centering\small
\begin{tabular}{@{}llrrrr@{}}
\toprule
Device & Window & \sys & \qrisk & Random & \sys controls\\
\midrule
Fez & W1 & $-3.58$ & $-2.30$ & $-1.06$ & $+0.23$ \\
Fez & W2 & $+2.33$ & $+2.98$ & $+2.16$ & $-2.93$ \\
Fez & Both & $-0.62$ & $+0.34$ & $+0.55$ & $-1.35$ \\
\midrule
Marrakesh & W1 & $+0.36$ & $-1.30$ & $-3.12$ & $+2.94$ \\
Marrakesh & W2 & $-2.35$ & $-0.75$ & $-2.00$ & $-3.41$ \\
Marrakesh & Both & $-1.00$ & $-1.03$ & $-2.56$ & $-0.24$ \\
\bottomrule
\end{tabular}
\end{table}

\paragraph{Reversal across windows.}
Table~\ref{tab:hardware} shows that neither entry yields a stable
mean improvement. Fez moves from $-0.00358$ to $+0.00233$;
Marrakesh moves from $+0.00036$ to $-0.00235$. Averaging both
windows gives $-0.00062$ on Fez and $-0.00100$ on Marrakesh.
Both conditional intervals include zero. The data do not justify a
claim of a consistent improvement or a general claim of harm.

The reversals also appear within circuits (Fig.~\ref{fig:paired}).
Only three Fez positives and one Marrakesh positive improve in both
windows. Five and two, respectively, worsen twice. The remaining
seven Fez and twelve Marrakesh positives reverse sign. For one, two
and four copies, respectively, the two-window means in thousandths
are $+0.50,-0.75,-1.62$ on Fez and $-1.00,+0.83,-2.82$ on
Marrakesh. The five contexts per group differ; these exploratory
comparisons do not show larger gains for removing more copies.

\paragraph{Comparators and unchanged inputs.}
Table~\ref{tab:comparators} shows that the Fez reversal is also
present for both other reorderings. In fact, the upstream pass
and \sys emit identical ordered instruction signatures for 14 of the
15 Fez positives. Their separate samples should not be interpreted as
evidence of different compilation quality on those cases. None of the
15 Marrakesh positives has identical signatures across these two
passes, yet both passes give a small negative two-window mean there.

The \sys control inputs and outputs have identical instruction
sequences. Even so, their mean differences in the second window are
$-0.00293$ and $-0.00341$. Such changes are possible without a
circuit intervention. The controls illustrate variability at the scale
of the observed effects; their small size and partially shared contexts
preclude treating them as an independent estimate of a universal noise
floor.

\subsubsection{Screening candidate CZ constraints on hardware}
\label{sec:cz-screen}

The replay asks what the compiler does \emph{given} a rule. To ask
whether we should install either rule, we ran a separate screen on
IBM Fez and Kingston on December 26, 2026 (UTC). Kingston did not
replace Marrakesh in the earlier experiment. We tested both candidate
pairs on each device, together with a distant pair that serves only
as a diagnostic. The nearest endpoints of the two edges are one link
apart for each candidate and six links apart for the control.

\paragraph{Paired schedules.}
Each four-qubit mirror uses a random Clifford sequence, its inverse
and a mask giving a known output string. In each two-slot interval,
each edge executes early (E) or late (L). The four variants share
the same non-delay operations and modeled duration. Let $p_{ab}$ be
the fraction of shots returning the expected string when the first
edge uses slot $a$ and the second uses slot $b$. For each seed we compute
\[
  G = 100\,(p_{EL}+p_{LE}-p_{EE}-p_{LL})/2 .
\]
Positive $G$ favors separation, in percentage points.
Each device ran one job comprising three edge pairs, twelve seeds
(1000--1011) and four schedules, with 512 shots per circuit.
The two jobs executed 288 circuits for a total of 147,456 shots. The seed, not
the shot, is the unit of comparison. We observe the submitted schedules
and returned strings, not the physical pulse start times.

\begin{table}[tb]
\centering\small
\caption{Hardware screen only. The first edge is always $(1,2)$.
Each cell gives mean $G$ in percentage points and the number of
seeds for which $G>0.5$. The distant pair cannot become a rule.}
\label{tab:cz-screen}
\begin{tabular}{@{}llrr@{}}
\toprule
Role & Second edge & Fez & Kingston \\
\midrule
Path & $(3,4)$ & $+0.28$ (5/12) & $+0.33$ (6/12)\\
Branch & $(3,16)$ & $-0.50$ (1/12) & $+0.12$ (3/12)\\
Distant control & $(8,9)$ & $+6.10$ (12/12) & $+5.57$ (12/12)\\
\bottomrule
\end{tabular}
\end{table}

\paragraph{Decision and protocol deviation.}
The protocol requires at least 11 of 12 seeds to exceed 0.5 percentage
points in \emph{each} of two stages. A passing distant control in
\emph{either} stage vetoes all candidates on that device.
Neither candidate passed even the screen, and the control triggered
the veto on both devices (Table~\ref{tab:cz-screen}).
The protocol called for confirmation with new seeds after at least
24 hours even following a negative screen. We stopped after screening
because the second stage could no longer change eligibility. This
was a decision after observing the data, not a planned stopping rule.
We therefore make no claim about replication, persistence across
calibrations or the cause of the distant contrast. No measured
exclusion rule was installed, and we did not run a downstream
application trial of these constraints.

\paragraph{Answer to RQ3.}
Changing only the target changed which occurrences disappeared.
Composing the rewrite and the scheduler enforced both supplied
objectives on the mixed inputs. These are compiler properties.
The paired QRisk runs did not show a consistent reduction in
distribution error, and the CZ screen supplied no eligible rule.
Neither result establishes that all hardware profiles are ineffective.

%% file: discussion.tex
\section{Interpretation and limitations}

The experiments support three different decisions about an extension.
The planner can decide whether the preceding steps supply its inputs.
The verifier can decide whether the proposed result satisfies specific
checks. Neither can decide whether a hardware preference is worth
enforcing. A developer needs different evidence for each decision.

\paragraph{What is extensible today?}
The three plugins illustrate different costs. For FakeMarrakesh,
the existing superconducting representation suffices. For ions, the
new code defines native parameters and synthesizes a new gate stream.
For atoms, a legal sequence of gates can still have an illegal
trajectory. The shared verifier interface accommodates both checks,
but their substance comes from the plugins. The models omit
calibration-dependent pulse constraints, parallel transport and
collective motion. All inputs are small static circuits. We have
neither submitted the JSON outputs to a vendor nor evaluated ion
or atom hardware. The offline study cannot support a claim about
fidelity on those platforms.

\paragraph{Where does isolation help?}
A snapshot prevents an analysis from changing the live program
through its argument. It cannot make the returned value trustworthy
or isolate arbitrary effects of Python code. The paired measurements
compare two particular implementations, both using custom adapters.
They do not measure a full compilation from source to hardware.
For an inexpensive query on a large schedule, an immutable index
could avoid copying the entire schedule. Such a change would need to
preserve the behavior tested by the injected writes.

\paragraph{What does the profile predict?}
The historical observations precede execution by months. Device and
pattern are confounded in the hardware samples. The two QRisk dates do not
separate calibration drift, a weak predictor and a weak physical
intervention. We selected contexts with known exposure, not a random
sample of applications. Multiplicity varies with context and is not a
controlled dose. One active entry per device also means the study
cannot establish an advantage for componentwise over scalar descent.
There is no prespecified practical equivalence margin; intervals
covering zero are not evidence of equal hardware behavior.

In the timing replay, moving a zero-duration rotation changed the
projected sequence without changing the positive-duration events.
The frame state or a downstream rewrite could still change. By
contrast, separating CZ gates changes the requested intervals
directly. The largest measured contrast in the screen arose on
the distant control, not on the two candidate pairs. We cannot
attribute it to a particular coupling mechanism. Substituting that
control for a candidate after observing the result would defeat the
purpose of the screen.

\paragraph{When would we enable a policy?}
For an exclusion to qualify under the stated rule, a candidate must
pass both stages and its control must fail both. The first-stage veto
settles eligibility here. It leaves open whether the contrast itself
would repeat, since we did not run the planned confirmation. For a
future eligible profile, one would freeze the exclusions and test
preselected, held-out programs under ordinary, selective and fully
serial scheduling. Reporting both exposed and unexposed placements
would distinguish savings on conflicting inputs from the benefit of
leaving other inputs alone.

\section{Related work}

\paragraph{Extensible compilation.}
Qiskit provides pass managers and transpiler plugins~\cite{pm,plugins};
tket targets multiple architectures~\cite{tket}, and BQSKit provides
passes and workflows~\cite{bqskit}. XACC combines an extensible
front end with a common low-level representation across
accelerators~\cite{xacc}. These systems establish that passes and
targets can be selected independently. The question we study is
what the host must retain when an extension changes the physical
representation or accepts a program mapped elsewhere. In particular,
the latter client requires a relation to its original circuit, not
just an output accepted by the target. Our configurable Qiskit
adapter implements comparable workflow checks. Its agreement with
\sys in RQ1 rules out treating configurability itself as a unique
feature.

\paragraph{Levels of representation.}
MLIR supplies dialects, passes and analysis invalidation~\cite{mlir,mlirpm}.
The IBM Quantum Engine Compiler uses MLIR dialects and a hierarchical
target model to lower programs toward control hardware~\cite{qec}.
OpenQASM~3 can express timing and pulse-level information alongside
circuit operations~\cite{oq3}. In \sys the levels classify what a
registered value commits to, independently of its carrier. The
planner can therefore connect a Qiskit circuit, an MLIR-backed
rewrite and a Python schedule without requiring all plugins to use
the same language or implementing a pulse backend.

\paragraph{Semantics and search.}
QIRO and QSSA encode quantum data flow using SSA~\cite{qiro,qssa}. Linear use
records continuity of a wire, but cannot by itself recover the source
layout or a retained classical destination. Giallar studies automated
verification of Qiskit transformations~\cite{giallar}. Our proof concerns
a restricted permutation model and is complemented by executable checks
at the SDK boundary. Quartz searches a broader space of verified circuit
equivalences~\cite{quartz}. Restricting our search to permutations
deliberately rules out useful gate replacements in exchange for
preserving physical operands, gate identities and parameters.

\paragraph{Hardware information.}
Crosstalk-aware scheduling uses characterization data to reason about
concurrent operations~\cite{murali}. Our scheduler takes an explicit exclusion relation and checks it
during replay. We do not infer a pairwise conflict from the error
of either gate alone. Our reordering pass instead acts on an untimed
trace. \qrisk identifies candidate patterns and supplies a
commuting-disruption baseline~\cite{qrisk,baseline}. We reuse that work
rather than attributing either discovery or commutation to this paper.
The controlled switch isolates the compiler's use of a physical profile,
and the comparison of detectors shows why that profile must name its
matching convention as well as its device.

\section{Conclusion}

\sys lets an extension introduce the representation its hardware
decision needs. The same planner connected a circuit mapper, an ion
synthesizer and a scheduler for moving atoms. On the physical entry
path, a developer could add a CZ timing policy without changing the
gate reorderer. An ill-ordered recipe failed before either pass ran.
The host isolated unintended writes, at a measurable cost, but a
fresh analysis could still return a wrong answer.

Changing a target changed which patterns disappeared. Adding a
scheduler changed which operations could overlap. Neither observation
establishes an improvement in output accuracy. The two-window study
found no consistent reduction in error, and the separate CZ screen
admitted no exclusion. Keeping device preferences outside the planner
lets a developer withdraw a rule without discarding the compiler
support needed to test its replacement.

\section*{Reproducibility}

The \href{https://github.com/wjy99-c/MLIRQ}{MLIRQ repository}
contains the compiler and drivers. For the host experiment, check out
\href{https://github.com/wjy99-c/MLIRQ/tree/c475dcc3acd9825ca46657d6a0fff200b532ae42}{\code{c475dcc3acd9}},
install the experiments extra with Python 3.12.16, Qiskit 2.5.2, NumPy 2.5.5 and IBM Runtime 0.47.0, and run
the \href{https://github.com/wjy99-c/MLIRQ/blob/c475dcc3acd9825ca46657d6a0fff200b532ae42/examples/evaluate-architectures.py}{offline evaluation driver} with \code{-{}-output} and a
new directory. For the model evolution, fault and cost experiments,
use the \href{https://github.com/wjy99-c/MLIRQ/tree/1471f2c796435c36594dd0b90d181678a87c37c8}{experiment snapshot \code{1471f2c79643}}.
The original artifact names refer to work packages: extension size
and evolution (1 and 2) address RQ1, while injected faults and
overhead (3 and 4) address RQ2. The
\href{https://github.com/wjy99-c/MLIRQ/blob/1471f2c796435c36594dd0b90d181678a87c37c8/docs/rq4-overhead.md}{timing protocol}
specifies the environment and both garbage collection settings.

For the target switch, build \code{mlirq-opt} with
LLVM/MLIR 18 at
\href{https://github.com/wjy99-c/MLIRQ/tree/49c77f68d80dda9366eb86abb8ebd96b2cfd254a}{\code{49c77f68d80d}}
and run the \href{https://github.com/wjy99-c/MLIRQ/blob/49c77f68d80dda9366eb86abb8ebd96b2cfd254a/scripts/target_specialization.py}{specialization driver}.

The \href{https://github.com/wjy99-c/MLIRQ/tree/8e236ff30e08a5d2685b6e05e91bd10f748f4ba3}{two-window hardware campaign}
used LLVM 18.1.3, Python 3.12.16, Qiskit
2.5.2 and IBM Runtime 0.47.0. Catalog extraction and baseline execution
used different \qrisk revisions~\cite{qriskcode,baseline}. 

The \href{https://github.com/wjy99-c/MLIRQ/blob/af58c723fd8c2729aecc4a85a6b881b585dd0e7b/docs/rq3-specialization.md}{schedule replay}
uses the saved device timing and compiled blocks; it requires no
connection to a processor. The
\href{https://github.com/wjy99-c/MLIRQ/blob/af58c723fd8c2729aecc4a85a6b881b585dd0e7b/docs/rq3-cz-probes.md}{CZ protocol}
specifies the two stages. Only the screen was executed on hardware.
The analysis uses the expected string for each submitted circuit,
not the most frequent measured outcome.

\begin{acks}
The author acknowledges the use of IBM Quantum services for this work.
The views expressed are those of the author and do not reflect the
official policy or position of IBM or the IBM Quantum team.
OpenAI's ChatGPT and Codex assisted with software development, experiment
scripting, analysis, literature search, manuscript drafting and typesetting.
\end{acks}

\section*{Data-Availability Statement}
The \href{https://github.com/wjy99-c/MLIRQ/tree/0de2486abe829032774eb0e124b57e40051b8aa1/campaign}{archived hardware snapshot}
contains the \href{https://github.com/wjy99-c/MLIRQ/tree/0de2486abe829032774eb0e124b57e40051b8aa1/campaign/runs}{two-window records}
and the \href{https://github.com/wjy99-c/MLIRQ/tree/0de2486abe829032774eb0e124b57e40051b8aa1/campaign/cz-probes-v1}{separate CZ screens}.
The former store per-method counts and ideal probabilities; the
latter store the plan, counts and seed-level contrasts by processor.
The offline analysis uses saved data. It cannot reconstruct past
device conditions or server-side pulse schedules.